\documentclass[10pt,letterpaper,twocolumn]{article}

\usepackage[left=2.25cm,right=2.25cm,top=3.35cm,bottom=3.35cm,columnsep=0.7cm]{geometry}
\usepackage{mathptmx}
\usepackage{amsmath,amssymb}
\usepackage{graphicx}
\usepackage{tikz}
\usetikzlibrary{positioning}
\usetikzlibrary{calc}
\usepackage{booktabs}

\usepackage{subcaption}
\usepackage{float}
\usepackage{tabularx}
\usepackage{siunitx}
\usepackage{xcolor}
\usepackage{titlesec}
\usepackage{microtype}
\usepackage[colorlinks=true,linkcolor=black,citecolor=black,urlcolor=blue,
  pdftitle={One Wheel Is Enough: Control Strategies for the 3+1 Actuator
  Architecture Across Small Satellite Mission Profiles},
  pdfauthor={Niclas Scheuer, Patrick McKeen, Kerri Cahoy}]{hyperref}

\titleformat{\section}{\normalsize\bfseries}{\thesection.}{0.5em}{}
\titleformat{\subsection}{\normalsize\itshape}{\thesubsection}{0.5em}{}
\titleformat{\subsubsection}{\normalsize\itshape}{\thesubsubsection}{0.5em}{}
\titlespacing*{\section}{0pt}{0.65\baselineskip}{0.2\baselineskip}
\titlespacing*{\subsection}{0pt}{0.5\baselineskip}{0.1\baselineskip}
\titlespacing*{\subsubsection}{0pt}{0.4\baselineskip}{0.08\baselineskip}

\AtBeginDocument{
  \setlength{\abovedisplayskip}{2.5pt plus 1pt minus 1pt}
  \setlength{\belowdisplayskip}{2.5pt plus 1pt minus 1pt}
  \setlength{\abovedisplayshortskip}{1pt plus 1pt}
  \setlength{\belowdisplayshortskip}{1pt plus 1pt}
  \setlength{\parskip}{0pt}
  \setlength{\abovecaptionskip}{3pt}
  \setlength{\belowcaptionskip}{1pt}
  \setlength{\parindent}{1em}
}
\allowdisplaybreaks

\title{\normalsize IAC-26,B4,6A,2,x109468\\[1em]
\Large One Wheel Is Enough: Control Strategies for the 3+1 Actuator
Architecture Across Small Satellite Mission Profiles}

\author{Niclas Scheuer$^{a}$, Patrick McKeen$^{b*}$, Kerri Cahoy$^{b}$\\[0.6em]
\small\itshape $^{a}$\,Department of Mechanical and Process Engineering, ETH Z\"urich,
Z\"urich, Switzerland\\
\small\itshape $^{b}$\,Department of Aeronautics and Astronautics,
Massachusetts Institute of Technology, Cambridge, MA, USA\\[0.1em]
\normalsize\itshape $^{*}$\,Corresponding author, pmckeen@mit.edu}

\date{}

\begin{document}
\twocolumn[
\begin{@twocolumnfalse}
\maketitle

\begin{abstract}
Small satellites commonly employ either magnetorquers alone or a full reaction-wheel set for attitude control, leaving intermediate actuator architectures comparatively unexplored. This paper investigates one such architecture, the ``3+1'' architecture, consisting of three orthogonal magnetorquers and a single variable-speed reaction wheel. We ask how much capability of a conventional three-wheel system can be recovered with only one wheel. Geometric analysis shows that the additional wheel substantially expands the instantaneous control authority of the magnetorquer system: in most attitudes, the combined actuators can generate three-axis torque while the wheel contributes to disturbance rejection.
The 3+0, 3+1, and 3+3 architectures are compared in disturbance-inclusive 6U simulations using both vector and quaternion attitude objectives. Across the disturbance-inclusive 6U simulations, median final attitude errors ranged from 89$^\circ$--135$^\circ$ for 3+0, 0.72$^\circ$--0.97$^\circ$ for 3+1, and 0.72$^\circ$--0.96$^\circ$ for 3+3, demonstrating that one reaction wheel recovers most of the full configuration's nominal pointing performance.
First-order sizing studies relate actuator authority to disturbance-rejection and momentum-management requirements, providing practical design guidance for the 3+1 architecture.
The principal limitation of 3+1 is not nominal pointing authority but momentum management. We compare discrete pointing/desaturation mode switching, continuous pointing-and-unloading co-allocation, and a finite-horizon planner that exploits predicted magnetic geometry to jointly manage attitude error, wheel momentum, and actuator constraints. These approaches expose a trade between pointing accuracy, pointing availability, momentum regulation, and onboard compute requirements.
The results show that the progression from 3+0 to 3+3 is strongly nonlinear: under the conditions studied, a single reaction wheel moves system performance much closer to 3+3 than to 3+0, making 3+1 a potentially attractive SWaP-C architecture for missions whose pointing requirements are compatible with active momentum management.
\end{abstract}
\vspace{1em}
\end{@twocolumnfalse}
]

\section{Introduction}\label{sec:introduction}
Small satellite attitude control is normally achieved one of two ways: magnetorquers only or a full set of reaction wheels. A triad of orthogonal magnetorquers (MTQs) is lightweight and has no moving mechanisms, but can only produce torque perpendicular to the local magnetic field. Three or more reaction wheels (RWs) provide fast, precise three-axis control, while adding precision mechanisms and stored momentum that must be unloaded. Between these choices is a system with three magnetorquers and one variable-speed reaction wheel, written 3+1 here.

We evaluate 3+1 as a primary attitude-control architecture and ask what pointing capabilities it can provide and what ultimately limits its performance. Adding a single reaction wheel to three magnetorquers substantially expands the available torque directions, providing instantaneous three-axis authority over much of the operating geometry. This capability comes with a corresponding challenge: the wheel has finite momentum capacity and must eventually be unloaded, potentially interrupting or degrading pointing. This paper therefore examines both sides of the 3+1 architecture: the pointing capability recovered by the first reaction wheel and the mission-level penalty associated with managing its momentum.

\subsection{Magnetorquers and Reaction Wheels}
\begin{figure}[t]
    \centering
    \begin{subfigure}[t]{0.48\linewidth}
        \centering
        \includegraphics[width=\linewidth]{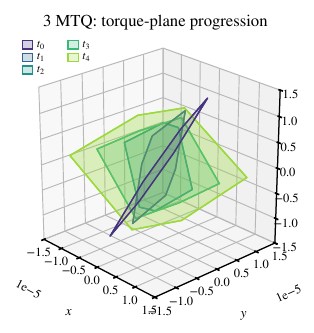}
        \caption{Magnetorquer triad torque envelope.}
        \label{fig:mtq_envelope}
    \end{subfigure}
    \hfill
    \begin{subfigure}[t]{0.48\linewidth}
        \centering
        \includegraphics[width=\linewidth]{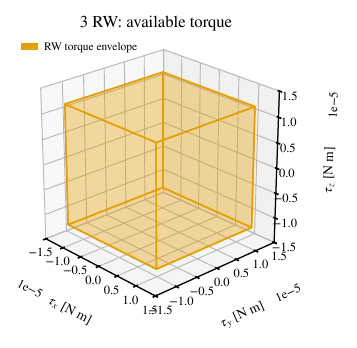}
        \caption{Reaction-wheel triad torque envelope.}
        \label{fig:rw_envelope}
    \end{subfigure}

    \caption{Time-varying torque authority of the conventional actuator architectures:
    (a) three magnetorquers and (b) three reaction wheels.}
    \label{fig:actuator_envelopes}
\end{figure}

Magnetorquers are electromagnets that generate control torque by interacting with an external magnetic field. They are lightweight, inexpensive, power-efficient, and contain no moving parts, making them particularly attractive for small satellites in low Earth orbit~\cite{Ovchinnikov2019MagneticSurvey, Miranda2012MagneticControl}. A set of three orthogonal magnetorquers can generate a bounded magnetic dipole $\mathbf{m} \in \mathbb{R}^3$. The resulting control torque is
\begin{equation}
    \boldsymbol{\tau}_m = \mathbf{m} \times \mathbf{B},
\end{equation}
where $\mathbf{B} \in \mathbb{R}^3$ is the local geomagnetic field. The cross product constrains the instantaneous torque to a plane perpendicular to $\mathbf{B}$, giving only two-dimensional instantaneous torque authority. As the spacecraft progresses along its orbit, however, the magnetic-field direction changes and the available torque plane rotates with it, as illustrated in Figure~\ref{fig:actuator_envelopes}(a).

Reaction wheels generate control torque by accelerating or decelerating a rotating mass, exchanging angular momentum with the spacecraft. A conventional three-wheel set provides direct three-axis torque authority within the torque and momentum limits of the wheels, enabling rapid and precise attitude control. Unlike magnetorquers, however, reaction wheels do not exchange angular momentum with the external environment during normal operation. Consequently, sustained external disturbances cause momentum to accumulate in the wheels until one approaches its maximum speed. This accumulated momentum must then be unloaded using an external actuator, typically magnetorquers or thrusters. Figure~\ref{fig:actuator_envelopes}(b) illustrates the three-dimensional reaction-wheel torque envelope.

\subsection{Hardware Choice}
Relative to a \mbox{3+3} bus, \mbox{3+1} removes two reaction
wheels and retains the same magnetorquers. Table~\ref{tab:swap}
gives representative per-unit values from published catalog data
\cite{catalog}. At this scale, removing two wheels saves roughly
{0.3--0.4}~kg and up to tens of watts of combined peak demand. These reductions in size,
weight, power, and cost (SWaP-C) repeat across a constellation.
It also removes the mounting, balancing, jitter,
thermal, acceptance, and lifetime analyses required from those two wheels.
\begin{table}[t]
    \centering
    \caption{Class-level figures for a {15}~mN\,m\,s CubeSat reaction
    wheel and a {0.6}~A\,m$^2$ magnetorquer rod, from published
    catalog data for flight-heritage units \cite{catalog}. Per unit.}
        \label{tab:swap}
        \small
        \setlength{\tabcolsep}{4pt}\begin{tabular}{@{}lll@{}}
        \toprule
         & Reaction wheel & Magnetorquer rod \\
        \midrule
        Mass & {145--200}~g & ${\sim}{40}$~g \\
        Volume & ${\sim}{68}$~cm$^3$ & ${\sim}{18}$~cm$^3$ \\
        Peak power & up to {15}~W & ${\sim}{0.45}$~W \\
        Rotating hardware & rotor, bearings & none \\
    \bottomrule
    \end{tabular}
\end{table}

\subsection{Relation to prior work}\label{sec:1_3}
Magnetorquer-only and reaction-wheel systems are both supported by mature control methods. Magnetic control includes B-dot detumbling~\cite{stickler}, periodic feedback systems~\cite{lovera2002periodic, pittelkau1993}, nonlinear and projected magnetic feedback laws~\cite{lovera2004}, sliding-mode~\cite{wisniewski1998}, and planning-based approaches~\cite{gatherer2019}; see~\cite{Ovchinnikov2019MagneticSurvey} for an overview.

Conventional reaction-wheel systems use direct three-axis feedback control, while magnetorquers or other external actuators are typically used for momentum unloading. Established desaturation approaches include optimal magnetic unloading \cite{giulietti}, control allocation that separates pointing and unloading objectives \cite{tregouet}, continuous dumping through wheel-set nullspaces \cite{hoganschaub}, and combined globally stabilizing laws \cite{avanzini}.

One-wheel systems also have substantial flight heritage, primarily in momentum-bias architectures. SNAP-1 used a pitch-axis momentum wheel and three magnetic rods for approximately \SI{3}{\degree} nadir pointing \cite{snap1,snap1orbit}, while CanX-2 flew the same actuator complement on a three-kilogram nanosatellite \cite{canx2}. In these systems, the wheel primarily supplied stored angular momentum and gyroscopic stiffness, with the magnetorquers providing attitude correction and momentum regulation. Following reaction-wheel failures, FUSE also operated for years using one remaining wheel and magnetic torquer bars; the wheel controlled one axis while the magnetic actuators controlled the remaining axes, with science observations restricted to attitudes compatible with the available control authority \cite{fuse1rw,fuse2rw}.

Direct use of a single variable-speed wheel combined with magnetorquers as a control actuator has received less attention. Predictive-control studies of magnetically actuated dual-spin spacecraft command a wheel about a nominal bias momentum \cite{halverson,dualspinmpc}, while related CubeSat work has investigated fine pointing with one wheel and magnetic actuation under limited initial errors and disturbance models \cite{li2013,zhu2023}. In contrast, this work considers 3+1 as a primary, low-bias attitude-control architecture for general slew, acquisition, and pointing tasks, with the wheel and magnetorquers allocated jointly under actuator and momentum constraints.

\subsection{Contributions}
This work builds on generalized attitude-control~\cite{genacs}, estimation~\cite{estimation}, and trajectory-planning methods~\cite{planner, aas22810} previously developed by the authors. The methods are applied here to characterize 3+1 as an actuator architecture rather than to develop a new architecture-specific control law.

We first analyze how the addition of a single reaction wheel to a magnetorquer triad changes the instantaneous torque geometry relative to 3+0 and 3+3, and use this geometry to predict the resulting slew, disturbance-rejection, and momentum-unloading capabilities in Section~\ref{sec:geometric_analysis}. We then test these predictions through closed-loop slew and pointing simulations of the three architectures under common conditions in Section~\ref{sec:slewing_performance}. Analytical disturbance-rejection and actuator-sizing relationships are developed to identify the regimes in which 3+1 is practical in Section~\ref{sec:disturbance_rejection}. Section~\ref{sec:momentum_management} concerns itself with the principal operational limitation of the 3+1 architecture, reaction-wheel momentum management. We use two approaches for this problem: discrete mode switching between pointing and desaturation, and continuous co-allocation of pointing and unloading objectives. We quantify the resulting trade between momentum regulation, pointing accuracy, and pointing availability. As a third approach, we evaluate in Section~\ref{sec:planning} a feasibility-aware trajectory planner that uses knowledge of future magnetic geometry to jointly manage pointing and wheel momentum. Finally, representative mission-level studies in Section~\ref{sec:mission} evaluate the resulting pointing performance and operational availability of the 3+1 architecture. The resulting architectural trade space and its implications for small-satellite attitude control are discussed in Section~\ref{sec:discussion}.

\section{Geometric Analysis}\label{sec:geometric_analysis}
\subsection{Achievable Torque Sets}

Throughout this paper, all vectors and torques are expressed in the spacecraft
body frame.

Let $n_m$ and $n_w$ denote the number of magnetorquers
and reaction wheels, respectively. Their actuator-axis matrices are
defined as
\begin{align*}
    \mathbf{A}_m &=
    \begin{bmatrix}
        \hat{\mathbf a}_{m,1} & \cdots & \hat{\mathbf a}_{m,n_m}
    \end{bmatrix}
    \in \mathbb{R}^{3\times n_m},
    \\
    \mathbf{A}_w &=
    \begin{bmatrix}
        \hat{\mathbf a}_{w,1} & \cdots & \hat{\mathbf a}_{w,n_w}
    \end{bmatrix}
    \in \mathbb{R}^{3\times n_w},
\end{align*}
where each column is an actuator axis.

For the magnetorquers, let
$\mathbf{u}_m\in\mathbb{R}^{n_m}$ contain the commanded magnetic
dipole of each actuator. The total magnetic dipole is
\begin{equation*}
    \mathbf{m} = \mathbf{A}_m\mathbf{u}_m .
\end{equation*}
The resulting spacecraft torque is
\begin{equation}
    \boldsymbol{\tau}_m
    =
    \mathbf{m}\times\mathbf{B}
    =
    -[\mathbf{B}]_\times
    \mathbf{A}_m\mathbf{u}_m ,
    \label{eq:mtq_torque}
\end{equation}
where $\mathbf{B}\in\mathbb{R}^3$ is the local
geomagnetic field and
$[\cdot]_\times$ denotes the skew-symmetric cross-product matrix.

Let the admissible magnetorquer command set be
\begin{equation*}
    \mathcal{U}_m =
    \left\{
        \mathbf{u}_m\in\mathbb{R}^{n_m}
        \; \middle| \;
        \underline{\mathbf{u}}_m
        \leq \mathbf{u}_m
        \leq \overline{\mathbf{u}}_m
    \right\},
\end{equation*}
where the inequalities are applied elementwise. The instantaneous
magnetorquer torque envelope is therefore
\begin{equation*}
    \mathcal{T}_m(\mathbf{B})
    =
    \left\{
        -[\mathbf{B}]_\times
        \mathbf{A}_m\mathbf{u}_m
        \; \middle| \;
        \mathbf{u}_m\in\mathcal{U}_m
    \right\}.
\end{equation*}

For the reaction wheels, let
$\mathbf{u}_w\in\mathbb{R}^{n_w}$ contain the commanded wheel torques.
The corresponding torque applied to the spacecraft is
\begin{equation}
    \boldsymbol{\tau}_w
    =
    -\mathbf{A}_w\mathbf{u}_w .
    \label{eq:rw_torque}
\end{equation}

With the admissible command set
\begin{equation*}
    \mathcal{U}_w =
    \left\{
        \mathbf{u}_w\in\mathbb{R}^{n_w}
        \; \middle| \;
        \underline{\mathbf{u}}_w
        \leq \mathbf{u}_w
        \leq \overline{\mathbf{u}}_w
    \right\},
\end{equation*}
the reaction-wheel torque envelope is
\begin{equation*}
    \mathcal{T}_w
    =
    \left\{
        -\mathbf{A}_w\mathbf{u}_w
        \; \middle| \;
        \mathbf{u}_w\in\mathcal{U}_w
    \right\}.
\end{equation*}

Because the torques produced by the two actuator classes add, the
instantaneous torque envelope of the combined actuator architecture is
the Minkowski sum
\begin{equation}
    \boxed{
    \mathcal{T}(\mathbf{B})
    =
    \mathcal{T}_m(\mathbf{B})
    \oplus
    \mathcal{T}_w.
    }
    \label{eq:combined_torque_set}
\end{equation}

\begin{figure*}[!p]
    \centering

    \begin{subfigure}[t]{0.30\textwidth}
        \centering
        \includegraphics[width=\linewidth]{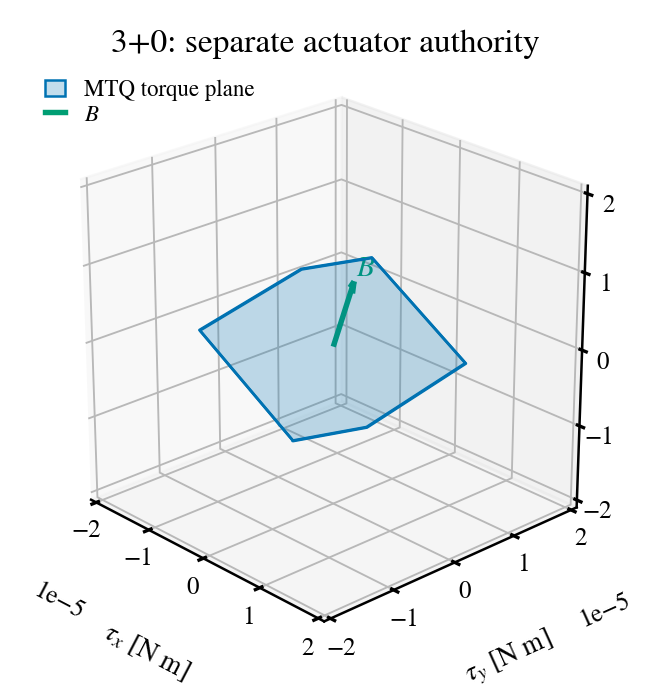}
        \caption{3+0, separate}
        \label{fig:torque_3p0_separate}
    \end{subfigure}
    \hfill
    \begin{subfigure}[t]{0.30\textwidth}
        \centering
        \includegraphics[width=\linewidth]{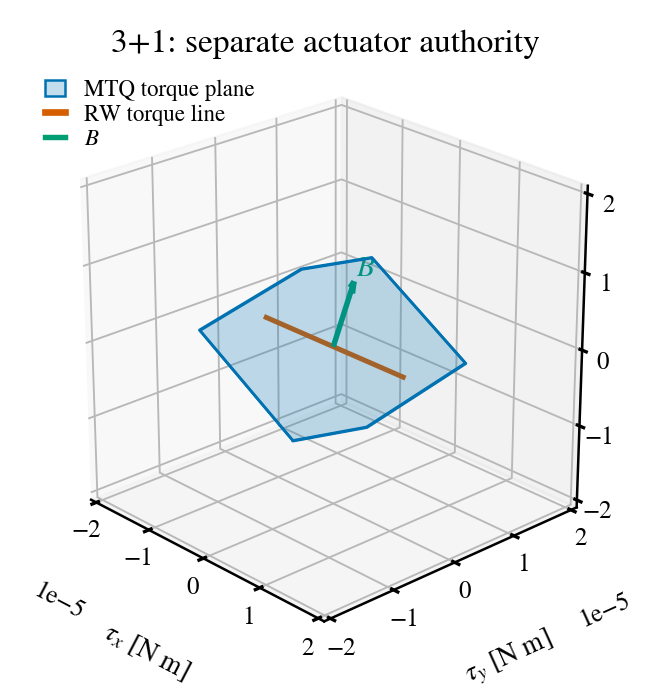}
        \caption{3+1, separate}
        \label{fig:torque_3p1_separate}
    \end{subfigure}
    \hfill
    \begin{subfigure}[t]{0.30\textwidth}
        \centering
        \includegraphics[width=\linewidth]{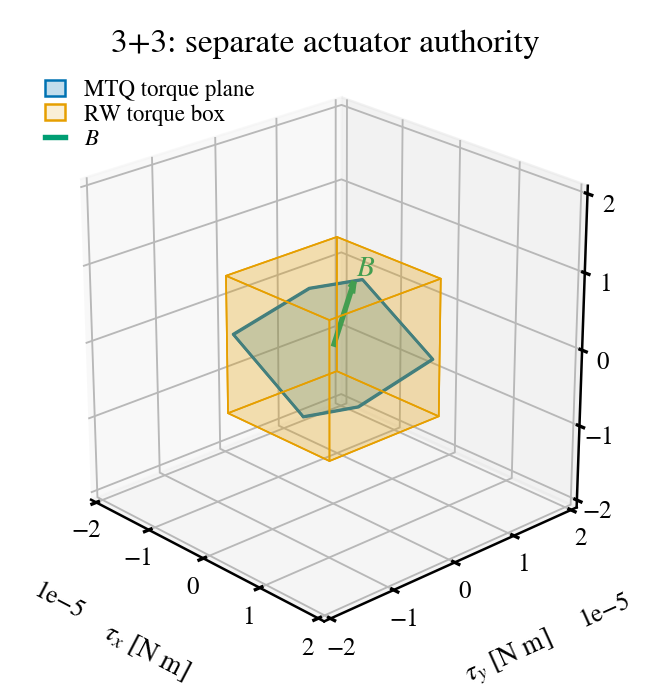}
        \caption{3+3, separate}
        \label{fig:torque_3p3_separate}
    \end{subfigure}

    \vspace{0.5em}

    \begin{subfigure}[t]{0.30\textwidth}
        \centering
        \includegraphics[width=\linewidth]{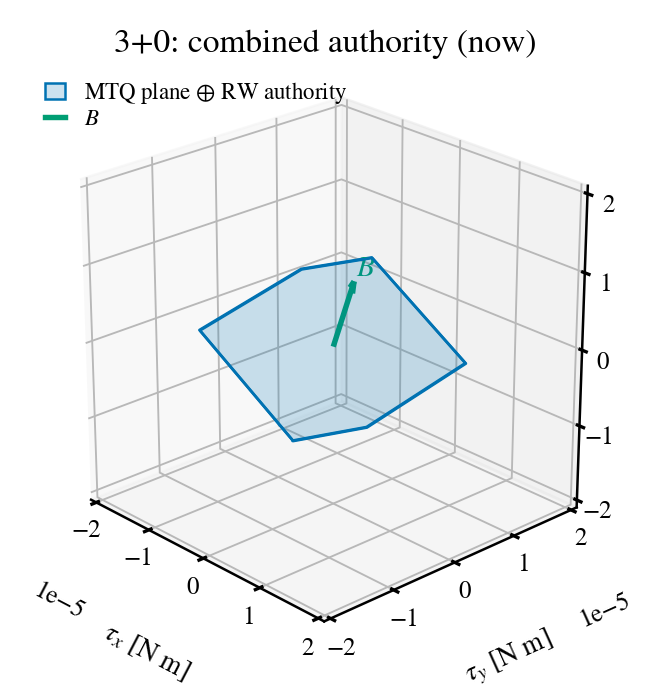}
        \caption{3+0, $t=t_0$}
        \label{fig:torque_3p0_now}
    \end{subfigure}
    \hfill
    \begin{subfigure}[t]{0.30\textwidth}
        \centering
        \includegraphics[width=\linewidth]{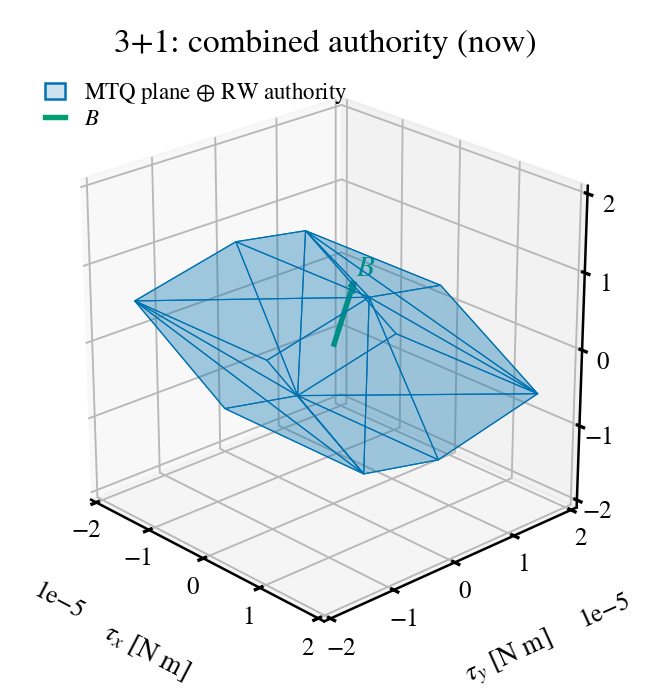}
        \caption{3+1, $t=t_0$}
        \label{fig:torque_3p1_now}
    \end{subfigure}
    \hfill
    \begin{subfigure}[t]{0.30\textwidth}
        \centering
        \includegraphics[width=\linewidth]{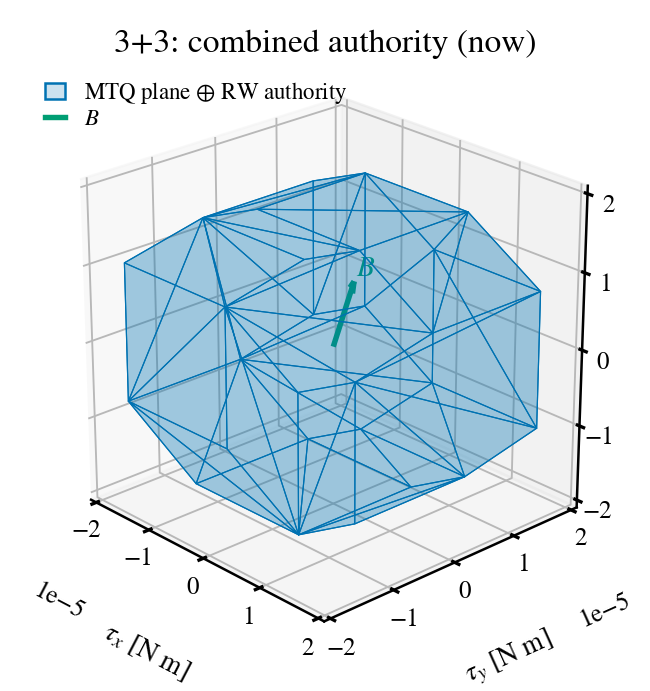}
        \caption{3+3, $t=t_0$}
        \label{fig:torque_3p3_now}
    \end{subfigure}

    \vspace{0.5em}

    \begin{subfigure}[t]{0.30\textwidth}
        \centering
        \includegraphics[width=\linewidth]{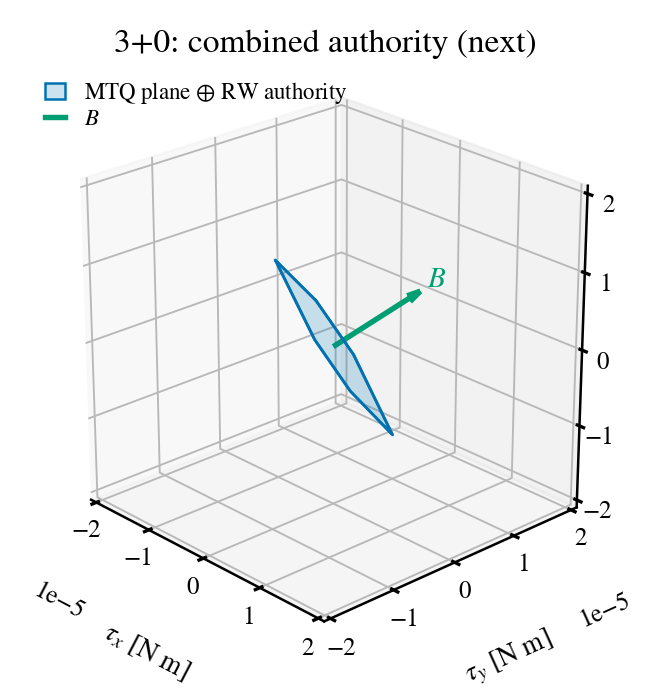}
        \caption{3+0, $t=t_1$}
        \label{fig:torque_3p0_next}
    \end{subfigure}
    \hfill
    \begin{subfigure}[t]{0.30\textwidth}
        \centering
        \includegraphics[width=\linewidth]{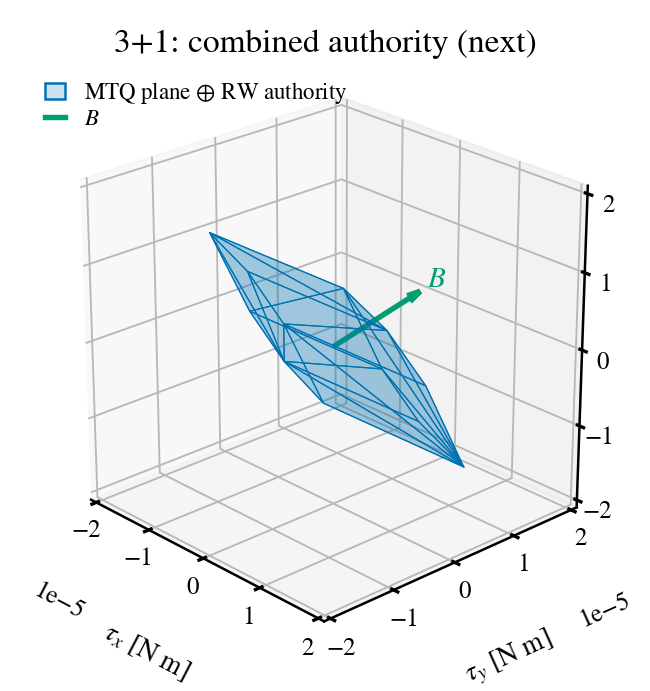}
        \caption{3+1, $t=t_1$}
        \label{fig:torque_3p1_next}
    \end{subfigure}
    \hfill
    \begin{subfigure}[t]{0.30\textwidth}
        \centering
        \includegraphics[width=\linewidth]{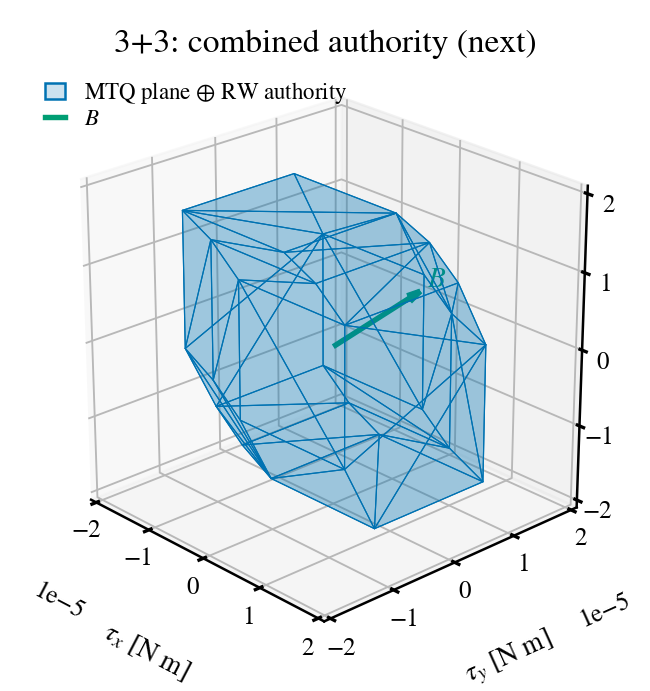}
        \caption{3+3, $t=t_1$}
        \label{fig:torque_3p3_next}
    \end{subfigure}

    \caption{Achievable torque sets for the 3+0, 3+1, and 3+3
    architectures with the instantaneous magnetic field direction $B$ shown. The first row shows the magnetorquer and reaction-wheel
    torque sets separately. The second row shows their combined achievable
    torque sets at the initial magnetic-field orientation, and the third row
    shows the combined sets after the magnetic-field orientation has changed.
    The combined torque set is the Minkowski sum of the individual actuator
    torque sets.}
    \label{fig:torque_envelopes}
\end{figure*}

Thus, for any instantaneous magnetic-field vector, the complete set of
body torques available to the spacecraft is obtained by adding every
feasible magnetorquer torque to every feasible reaction-wheel torque.
Figure~\ref{fig:torque_envelopes} visualizes these sets for the 3+0,
3+1, and 3+3 architectures.

\subsection{Torque Generation}\label{sec:torque_generation}

The dimensionality of the achievable torque set provides a direct geometric
measure of instantaneous torque authority. For 3+0,
$\mathcal{T}=\mathcal{T}_m$ is confined to the plane perpendicular to
$\mathbf{B}$ and therefore has only two-dimensional
instantaneous torque authority, as shown in
Figs.~\ref{fig:torque_3p0_now} and~\ref{fig:torque_3p0_next}.
As the spacecraft progresses along its orbit, however, the direction of
$\mathbf{B}$ changes and the magnetic torque plane rotates.
Consequently, torque directions unavailable at one instant can become
available later.

Adding a single reaction wheel fundamentally changes this geometry. The wheel contributes torque along its axis $\hat{\mathbf a}_w$, such that the combined 3+1 torque set spans $\mathbb{R}^3$ whenever
\begin{equation*}
\hat{\mathbf a}_w^{T}\mathbf{B} \neq 0.
\end{equation*}
Thus, 3+1 provides instantaneous three-dimensional torque authority for almost all wheel--field geometries, as illustrated in Figs.~\ref{fig:torque_3p1_now} and \ref{fig:torque_3p1_next}. Only when $\hat{\mathbf a}_w^{T}\mathbf{B}=0$, with the wheel axis lying in the magnetic torque plane, does the set become two-dimensional. Near this singular geometry, three-dimensional authority is retained but weakens in the added direction. Unlike 3+0, which relies on temporal variation of the magnetic field for three-axis control, 3+1 therefore provides direct three-axis authority almost everywhere.

\subsection{Disturbance Rejection}
Torque generation only considers whether a desired torque direction is
available; disturbance rejection additionally requires sufficient authority
in that direction. For an external disturbance
$\boldsymbol{\tau}_d$, instantaneous rejection is possible if
\begin{equation*}
    -\boldsymbol{\tau}_d
    \in \mathcal{T}(\mathbf{B}).
\end{equation*}
For a spacecraft expected to operate over arbitrary attitudes, disturbances
may act in any body-frame direction. A useful measure of disturbance
rejection is therefore the largest torque magnitude that can be opposed in
every direction.

For 3+0, the instantaneous torque set is planar and consequently always
contains an uncontrolled direction parallel to $\mathbf{B}$.
Thus, no nonzero disturbance magnitude can be rejected in every direction
instantaneously. The addition of one reaction wheel removes this null
direction for almost all magnetic geometries, giving 3+1 finite
three-dimensional disturbance-rejection authority. However, as
$\hat{\mathbf a}_w$ approaches perpendicularity with
$\mathbf{B}$, the combined torque volume becomes increasingly
thin and the minimum available torque over all directions decreases,
approaching zero at the singular geometry
$\hat{\mathbf a}_w^T\mathbf{B}=0$. A nonsingular 3+3 wheel set,
in contrast, maintains finite torque authority in all three dimensions
independently of the magnetic-field direction. Section~\ref{sec:disturbance_rejection}
quantifies these disturbance-rejection margins relative to representative
environmental torques and actuator sizes.

\subsection{Momentum Management}
\label{sec:momentum_management_geometry}

Reaction wheels accumulate momentum and must eventually be unloaded.
$\mathcal{T}_{\rm desat}$ denotes the torque space where reaction wheel and magnetorquer torque can cancel, enabling desaturation of the wheels without torquing the satellite. It is defined as

\begin{equation}
    \boxed{
    \mathcal{T}_{\mathrm{desat}}
    =
    \mathcal{T}_w
    \cap
    \left(-\mathcal{T}_m\right).
    }
    \label{eq:desaturation}
\end{equation}
For 3+1, a nonzero
wheel-unloading torque can be cancelled exactly by the magnetorquers only
when the wheel axis lies in the magnetic torque plane, i.e.,
\begin{equation*}
    \hat{\mathbf a}_w^T\mathbf{B}=0.
\end{equation*}
At all other instantaneous geometries, torque-free unloading is not possible.

The simultaneous pointing and unloading problem can be written directly as a desired magnetic torque $\boldsymbol{\tau}_m^\star$
\begin{equation*}
    \boldsymbol{\tau}_m^\star
    =
    \boldsymbol{\tau}_p-\boldsymbol{\tau}_w,
\end{equation*}
with feasibility requiring
\begin{equation*}
    \boldsymbol{\tau}_p-\boldsymbol{\tau}_w
    \in
    \mathcal{T}_m\!\left(\mathbf{B}(t)\right).
\end{equation*}

This is the same time-varying feasibility problem as 3+0 pointing:
a desired torque must lie within the instantaneous magnetic torque set, whose
orientation changes with $\mathbf{B}(t)$. For 3+1 desaturation, the desired magnetic torque simply contains both the pointing and unloading objectives. Thus, the geometric constraints governing 3+0 pointing reappear in 3+1 as constraints on simultaneous pointing and momentum unloading.

\subsection{Geometric Summary}
The geometric analysis predicts three key properties of the 3+1 architecture. First, adding a single reaction wheel expands the instantaneous torque set from a plane to a three-dimensional volume for almost all magnetic geometries. Second, disturbance rejection is similarly improved but remains dependent on the relative wheel--field geometry, with reduced authority near the singular configuration. Finally, momentum management emerges as the principal limitation: simultaneous pointing and torque-free desaturation reduce to the same time-varying magnetic feasibility problem as classical 3+0 control. The following sections test these predictions through closed-loop simulation and mission-level evaluation.

\section{Slewing Performance}\label{sec:slewing_performance}
\subsection{Control and Allocation}
Slewing performance is compared for the 3+0, 3+1, and 3+3 architectures using the common 6U spacecraft and simulation environment summarized in Table~\ref{tab:6u_estimator_setup}. The same high-level attitude controller is used in each case, so differences in performance arise primarily from the
available actuator authority and its allocation. Purposefully-tuned controllers for each architecture (especially 3+0) may have small improvements in performance, especially at longer time horizons. The shared controller is retained for comparability.

\begin{table}[t]
\centering
\caption{Reference 6U estimator-in-the-loop Monte Carlo setup. Each case
uses 100 randomized runs; architecture, allocator, and pointing-goal type
are varied.}
\label{tab:6u_estimator_setup}

\footnotesize
\setlength{\tabcolsep}{3pt}

\begin{tabularx}{\columnwidth}{@{}p{0.32\columnwidth}X@{}}
\toprule
\multicolumn{2}{@{}l}{\emph{Spacecraft}}\\
\midrule
Bus & 6U, {12.0}~kg \\
Inertia & $\operatorname{diag}({0.13},{0.10},{0.05})$~kg\,m$^2$ \\
Actuators & 3 body-axis MTQs; 0, 1, or 3 reaction wheels \\
Actuator limits & {0.6}~A\,m$^2$ MTQ dipole; {2}~mN\,m wheel torque;
{15}~mN\,m\,s capacity \\
\midrule

\multicolumn{2}{@{}l}{\emph{Environment and estimation}}\\
\midrule
Orbit & Circular, {400}~km, $i={97}^\circ$, period {5554}~s \\
Disturbances & Gravity-gradient, drag, SRP, and residual dipole \\
Estimator & Augmented square-root unscented Kalman filter with gyro bias estimation, {1}~s update \\
Sensors & 3-axis gyro, 3-axis magnetometer, and 2 star trackers \\
\midrule

\multicolumn{2}{@{}l}{\emph{Simulation and control}}\\
\midrule
Time step & $\Delta t={1}$~s \\
Duration & One orbit, {5554}~s by default \\
Monte Carlo & {100} randomized runs per case \\
Gains & $k_p=1.5\times10^{-4}$, $k_d=2.5\times10^{-2}$ \\
Desaturation & Disabled \\
Allocators & LP and QP \\
Pointing goals & Random quaternion and vector pointing \\
Architectures & 3+0, 3+1, and 3+3 \\
\bottomrule
\end{tabularx}
\end{table}

Following the generalized actuator-allocation framework of~\cite{genacs}, the attitude controller first generates a reference body
torque $\boldsymbol{\tau}_{\mathrm{ref}}$. For a quaternion
attitude objective, the attitude error is formed from the current attitude
$q$ and desired attitude $q_d$ as
\begin{equation*}
    q_e = q_d^{-1}\otimes q ,
\end{equation*}
and a proportional-derivative control law generates
\begin{equation*}
    \boldsymbol{\tau}_{p}
    =
    -k_p\,\operatorname{sgn}(q_{e,0})\,\mathbf q_{e,v}
    -k_d\,\boldsymbol{\omega}_e ,
\end{equation*}
where $q_{e,0}$ and $\mathbf q_{e,v}$ are the scalar and vector components
of the error quaternion and $\boldsymbol{\omega}_e$ is the angular-rate
error.

The allocator then maps the commanded body torque to feasible magnetorquer
and reaction-wheel commands. Using the actuator mappings defined in Equation~\ref{eq:mtq_torque}~\&~\ref{eq:rw_torque},
the instantaneous torque mapping is

\begin{equation*}
    \boldsymbol{\tau}
    =
    \underbrace{
    \begin{bmatrix}
        -[\mathbf B]_\times\mathbf A_m &
        -\mathbf A_w
    \end{bmatrix}}_{\mathbf G(\mathbf B)}
    \begin{bmatrix}
        \mathbf u_m\\
        \mathbf u_w
    \end{bmatrix}
    =
    \mathbf G(\mathbf B)\,\mathbf u ,
\end{equation*}
subject to the actuator bounds
$\underline{\mathbf u}\leq\mathbf u\leq\overline{\mathbf u}$.
Two generalized allocators are considered: A linear-programming allocator (LP), and a quadratic-programming allocator (QP).

The linear-programming allocator preserves the direction of the requested
torque and finds the largest feasible magnitude in that direction:

\begin{equation}
    \begin{aligned}
        \max_{\mathbf u,\alpha}\quad & \alpha\\
        \mathrm{s.t.}\quad
        & \mathbf G(\mathbf B)\mathbf u
        = \alpha\hat{\boldsymbol{\tau}}_{\mathrm{ref}},\\
        & \underline{\mathbf u}\leq\mathbf u\leq\overline{\mathbf u},\\
        & 0\leq\alpha\leq
        \left\|\boldsymbol{\tau}_{\mathrm{ref}}\right\|,
    \end{aligned}
    \label{eq:slew_lp}
\end{equation}
where
$\hat{\boldsymbol{\tau}}_{\mathrm{ref}}
=\boldsymbol{\tau}_{\mathrm{ref}}/
\|\boldsymbol{\tau}_{\mathrm{ref}}\|$.
The LP therefore returns either the requested torque or the largest feasible
scaled torque parallel to it.

The quadratic-programming allocator instead minimizes the Euclidean error
between the requested and achievable torque:

\begin{equation}
    \begin{aligned}
        \min_{\mathbf u}\quad &
        \left\|
        \mathbf G(\mathbf B)\mathbf u
        -
        \boldsymbol{\tau}_{\mathrm{ref}}
        \right\|_2^2\\
        \mathrm{s.t.}\quad &
        \underline{\mathbf u}\leq\mathbf u\leq\overline{\mathbf u}.
    \end{aligned}
    \label{eq:slew_qp}
\end{equation}

\begin{figure}[t]
        \centering
        \includegraphics[width=\linewidth]{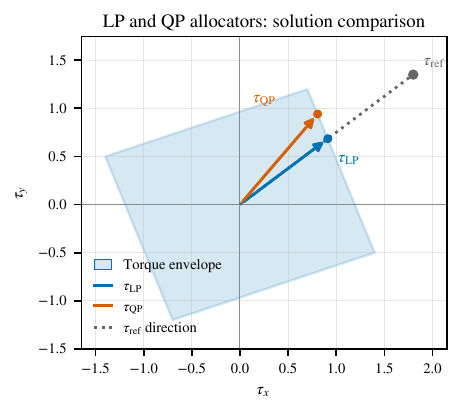}

    \caption{Geometric interpretation of generalized torque allocation.
    The LP preserves the requested torque direction and selects the largest
    feasible magnitude along that direction. The QP minimizes Euclidean
    torque error and may therefore change the torque direction when the
    requested torque lies outside the achievable set.}
    \label{fig:allocator_geometry}
\end{figure}

Unlike the LP, the QP may rotate the achieved torque away from the requested
direction when the command lies outside the achievable torque set.
Figure~\ref{fig:allocator_geometry} illustrates this geometric distinction.

Both full-quaternion and vector-pointing objectives are considered. The
former specifies the complete spacecraft attitude, whereas the latter only matches a body-fixed boresight to an inertial direction and leaves rotation about
that direction unconstrained.

\subsection{Pointing Performance}

\begin{figure}[t]
\centering
\includegraphics[width=\columnwidth]
{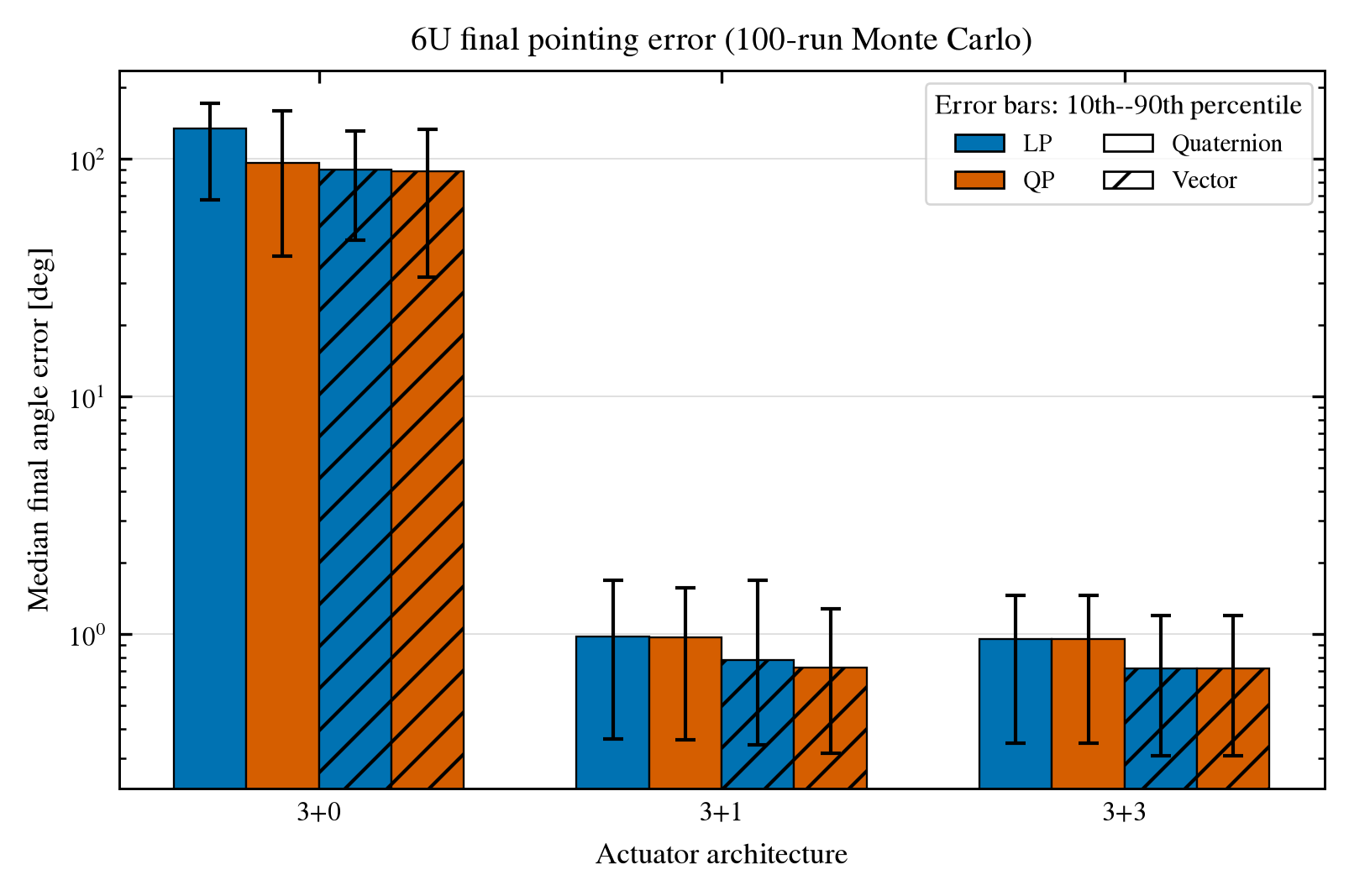}
\caption{Disturbance-inclusive final vector and quaternion pointing error for the 3+0, 3+1, and 3+3 architectures using LP and QP allocation. Error bars denote the median and 10th--90th percentile range over 100 Monte Carlo runs.}
\label{fig:slew_final}
\end{figure}

\begin{figure}[t]
\centering
\includegraphics[width=\columnwidth]{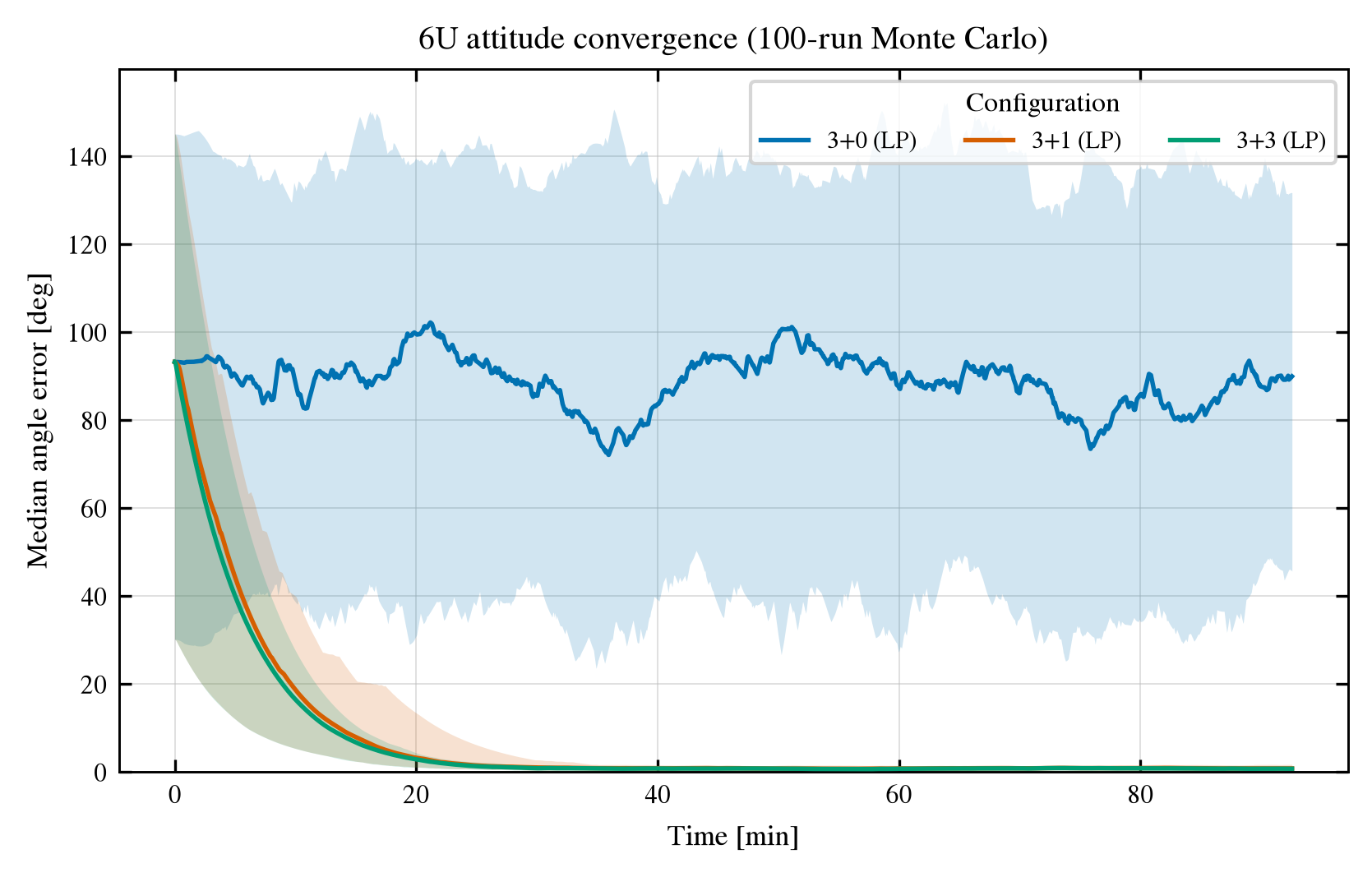}
\caption{Disturbance-inclusive vector-pointing convergence for the 3+0, 3+1, and 3+3 architectures using LP allocation. Lines denote the median and shaded regions the 10th--90th percentile range over 100 Monte Carlo runs.}
\label{fig:slew_vector_convergence}
\end{figure}

The disturbance-inclusive pointing results are shown in
Figure~\ref{fig:slew_final}, while Figure~\ref{fig:slew_vector_convergence} shows the clearest distinction:
3+0 does not consistently converge to the commanded pointing objective,
whereas both 3+1 and 3+3 rapidly reduce the initial attitude error.

The final-error results show the same trend (Figure~\ref{fig:slew_final}).
For vector pointing, median errors are $0.78^\circ$ (LP) and $0.72^\circ$
(QP) for 3+1, compared with $89.91^\circ$ and $88.96^\circ$ for 3+0 and
approximately $0.72^\circ$ for 3+3. For quaternion pointing, the
corresponding medians are $0.97^\circ$ for both LP and QP for 3+1,
$134.95^\circ$ and $96.34^\circ$ for 3+0, and approximately $0.96^\circ$
for 3+3. The architecture-level median trend is consistent across both
pointing objectives and both LP and QP allocation, although the 3+1 cases
retain occasional high-error outliers.

These results support the geometric analysis of
Section~\ref{sec:torque_generation}: the first reaction wheel provides a
qualitative increase in instantaneous torque authority. For the cases
considered here, this moves 3+1 pointing performance substantially closer
to 3+3 than to 3+0.

\section{Disturbance Rejection}\label{sec:disturbance_rejection}

Disturbance rejection can be evaluated directly using the LP allocator of
Equation~\ref{eq:slew_lp}. For a disturbance torque
$\boldsymbol{\tau}_d$, the requested torque is simply set to
\begin{equation}
    \boldsymbol{\tau}_{\mathrm{ref}}
    = -\boldsymbol{\tau}_d.
\end{equation}
The disturbance is fully rejected when the allocator can realize the complete
requested torque, i.e.,
\begin{equation}
    \alpha^\star =
    \left\|\boldsymbol{\tau}_d\right\|.
\end{equation}

As shown in Section~\ref{sec:geometric_analysis}, the instantaneous authority
of the 3+1 architecture is geometry-dependent and can become singular.
Consequently, no finite actuator sizing can guarantee rejection of an arbitrary
disturbance for all geometries. We therefore characterize disturbance rejection
statistically over randomized disturbance and magnetic-field directions.

\begin{figure}[t]
    \centering
    \includegraphics[width=\columnwidth]{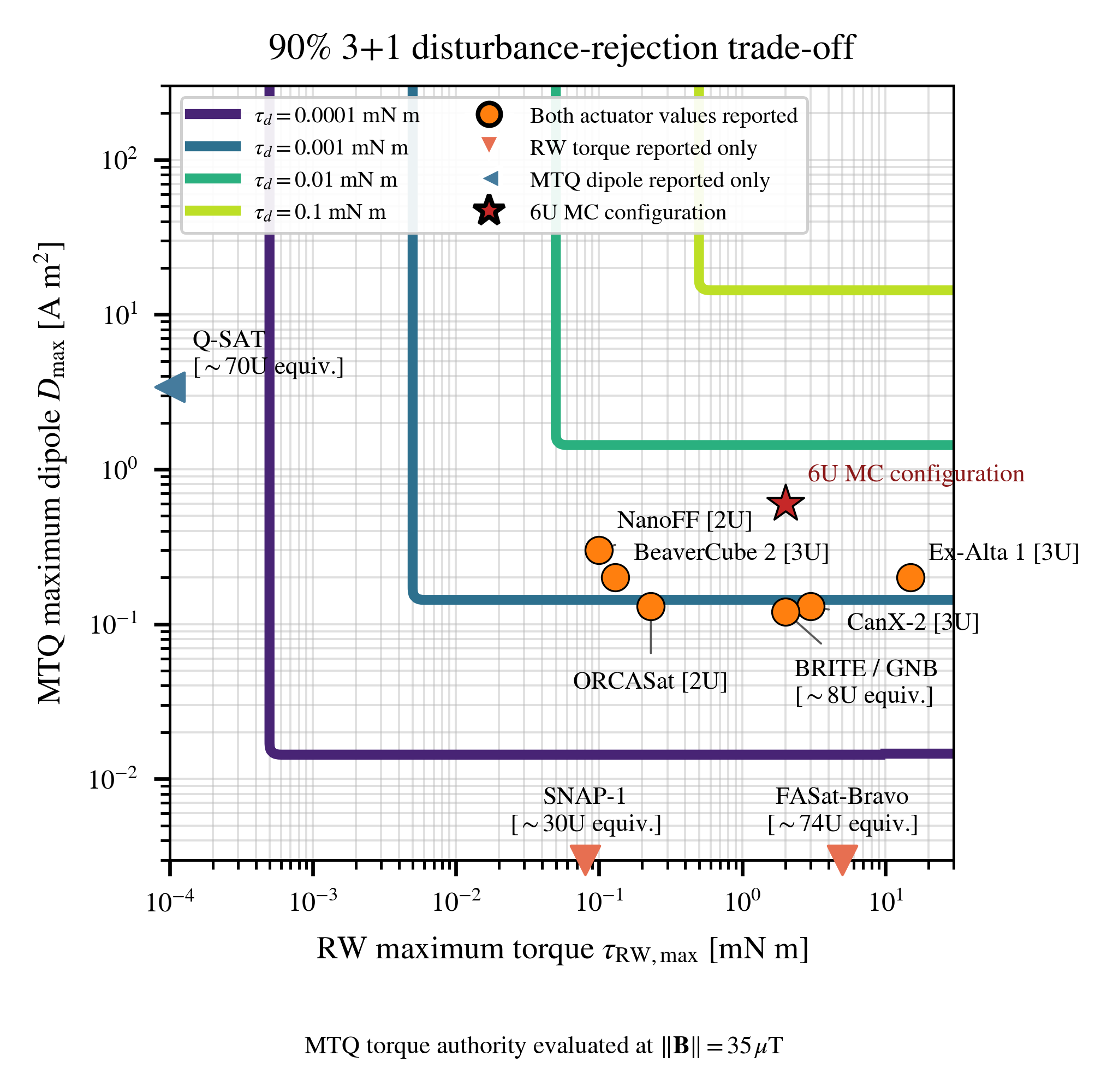}
    \caption{First-order 3+1 disturbance-rejection sizing trade-off.
    Each curve gives combinations of reaction-wheel torque and magnetorquer
    dipole that fully reject a disturbance of magnitude $\tau_d$ for 90\% of
    sampled disturbance and magnetic-field directions. MTQ authority is
    evaluated at $\|\mathbf B\|=35~\mu\mathrm{T}$. Representative spacecraft
    actuator combinations are shown where published values are available.}
    \label{fig:disturbance_rejection}
\end{figure}

Figure~\ref{fig:disturbance_rejection} provides a first-order actuator-sizing
map for this trade. For several disturbance magnitudes $\tau_d$, the curves
show combinations of reaction-wheel torque and magnetorquer dipole for which
90\% of the sampled geometries permit full disturbance rejection. The
characteristic knee of each curve identifies a balanced sizing region:
increasing either actuator substantially beyond this point provides little
additional benefit unless the other is also increased. More generally, the
architecture presents a trade between disturbance magnitude and geometric
coverage: larger disturbances require greater actuator authority, while
requiring rejection over a larger fraction of attitudes and magnetic-field
directions further increases the required sizing. A designer may therefore
estimate $\tau_d$ using a mission-specific disturbance model and use the figure
to select an appropriate 3+1 actuator combination. Representative flown
actuator combinations are included for comparison.

\section{Momentum Management}\label{sec:momentum_management}
As discussed in Section~\ref{sec:momentum_management_geometry}, momentum
management is the principal operational challenge of the 3+1 architecture.
We therefore consider two simple
strategies that trade pointing performance against momentum regulation. The
first uses explicit switching between pointing and desaturation modes, while
the second blends the two objectives continuously.

\subsection{Mode-Switching Desaturation}\label{sec:mode_switching}
\begin{figure}[t]
    \centering
    \resizebox{0.98\columnwidth}{!}{\begin{tikzpicture}[
    node distance=1.7cm,
    state/.style={
        draw=orange!60!black,
        fill=orange!6,
        rounded corners=4pt,
        minimum width=4.2cm,
        minimum height=1.2cm,
        line width=0.4pt,
        align=center,
        font=\small
    },
    statetitle/.style={
        font=\small\bfseries
    },
    statesub/.style={
        font=\scriptsize,
        text=gray!70!black
    },
    flow/.style={
        ->,
        gray!60!black,
        line width=0.8pt
    },
    flowlabel/.style={
        font=\scriptsize,
        text=gray!60!black,
        align=center
    }
]

\node[state] (pointing) {};
\node[statetitle] at ([yshift=4pt]pointing.center)
    {Pointing Mode};
\node[statesub] at ([yshift=-7pt]pointing.center)
    {LP vector pointing};

\node[state, below=1.7cm of pointing] (desat) {};
\node[statetitle] at ([yshift=4pt]desat.center)
    {Desaturation Mode};
\node[statesub] at ([yshift=-7pt]desat.center)
    {Wheel unloading};

\coordinate (righttop) at ([xshift=7mm]pointing.east);
\coordinate (rightbottom) at ([xshift=7mm]desat.east);

\draw[flow]
    (pointing.east)
    -- (righttop)
    -- (rightbottom)
    -- (desat.east);

\node[flowlabel, right=2pt]
    at ($(righttop)!0.5!(rightbottom)$)
    {$|h_{\mathrm{rw}}| \geq$\\[-1pt]
     $0.75\,h_{\max}$};

\coordinate (leftbottom) at ([xshift=-7mm]desat.west);
\coordinate (lefttop) at ([xshift=-7mm]pointing.west);

\draw[flow]
    (desat.west)
    -- (leftbottom)
    -- (lefttop)
    -- (pointing.west);

\node[flowlabel, left=2pt]
    at ($(leftbottom)!0.5!(lefttop)$)
    {$|h_{\mathrm{rw}}| \leq$\\[-1pt]
     $0.25\,h_{\max}$};

\end{tikzpicture}}
    \caption{Mode-switching momentum-management logic for the 3+1
    architecture. The spacecraft enters desaturation mode at 75\% wheel
    momentum capacity and returns to pointing mode once the momentum is
    reduced below 25\%.}
    \label{fig:desat_state_machine}
\end{figure}
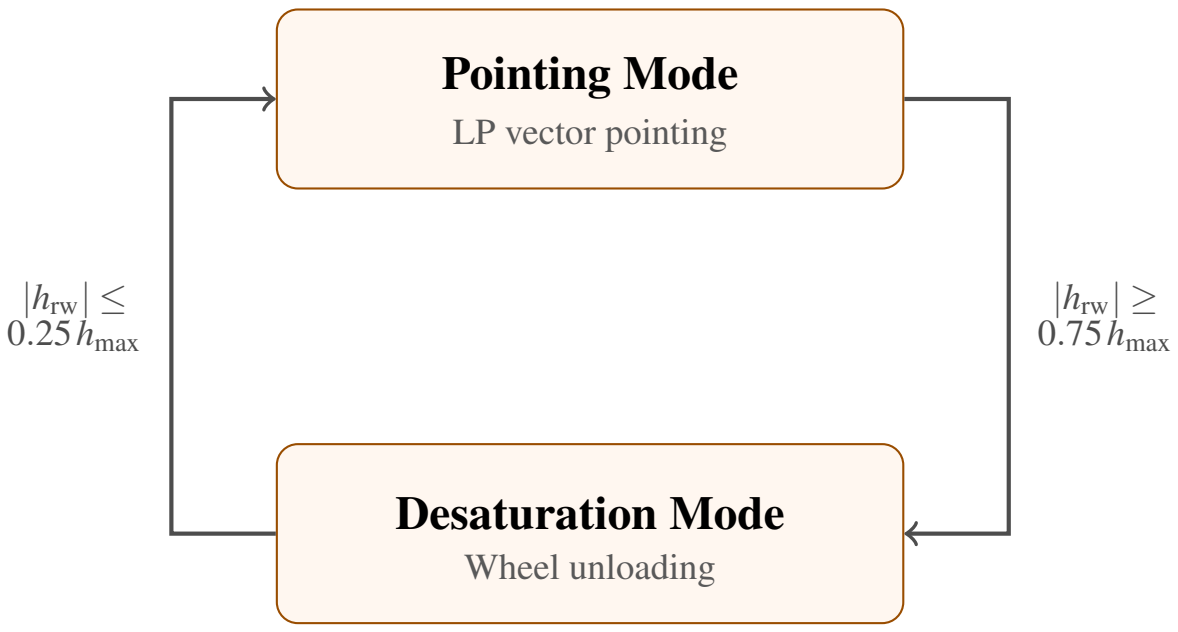

The mode-switching strategy separates pointing and momentum management into
two operating modes, as illustrated in Figure~\ref{fig:desat_state_machine}.
During normal operation, the spacecraft performs vector pointing using the
LP allocator and the reaction wheel is used without an explicit unloading
objective. When the wheel momentum exceeds
$0.75\,h_{\max}$, the controller enters a dedicated desaturation mode.

During desaturation, pointing is temporarily released and the
magnetorquers are used to reduce wheel momentum while damping spacecraft
rates. Let

\begin{equation*}
    \hat{\mathbf B}
    =
    \frac{\mathbf B}{\|\mathbf B\|},
    \qquad
    \boldsymbol{\omega}_{\perp}
    =
    \left(
        \mathbf I-\hat{\mathbf B}\hat{\mathbf B}^{T}
    \right)
    \boldsymbol{\omega}.
\end{equation*}
A magnetic rate-damping term is combined with a wheel-momentum dumping
command and projected into the achievable magnetic torque plane,

\begin{equation*}
    \boldsymbol{\tau}_{\mathrm{ref}}^{\star}
    =
    -k_d\boldsymbol{\omega}_{\perp}
    -
    \left(
        \mathbf I-\hat{\mathbf B}\hat{\mathbf B}^{T}
    \right)
    k_h
    \left(
        \mathbf h_{\mathrm{rw}}-\mathbf h_{\mathrm{target}}
    \right).
\end{equation*}

The corresponding actuators are obtained using the allocators from Section~\ref{sec:slewing_performance}. Because pointing is not maintained during
this mode, the available magnetic authority can be devoted primarily to
reducing wheel momentum and body rates. Once the wheel momentum falls below
$0.25\,h_{\max}$, the controller returns to normal pointing mode.

\begin{figure*}[!t]
    \centering
    \includegraphics[width=1.95\columnwidth]
    {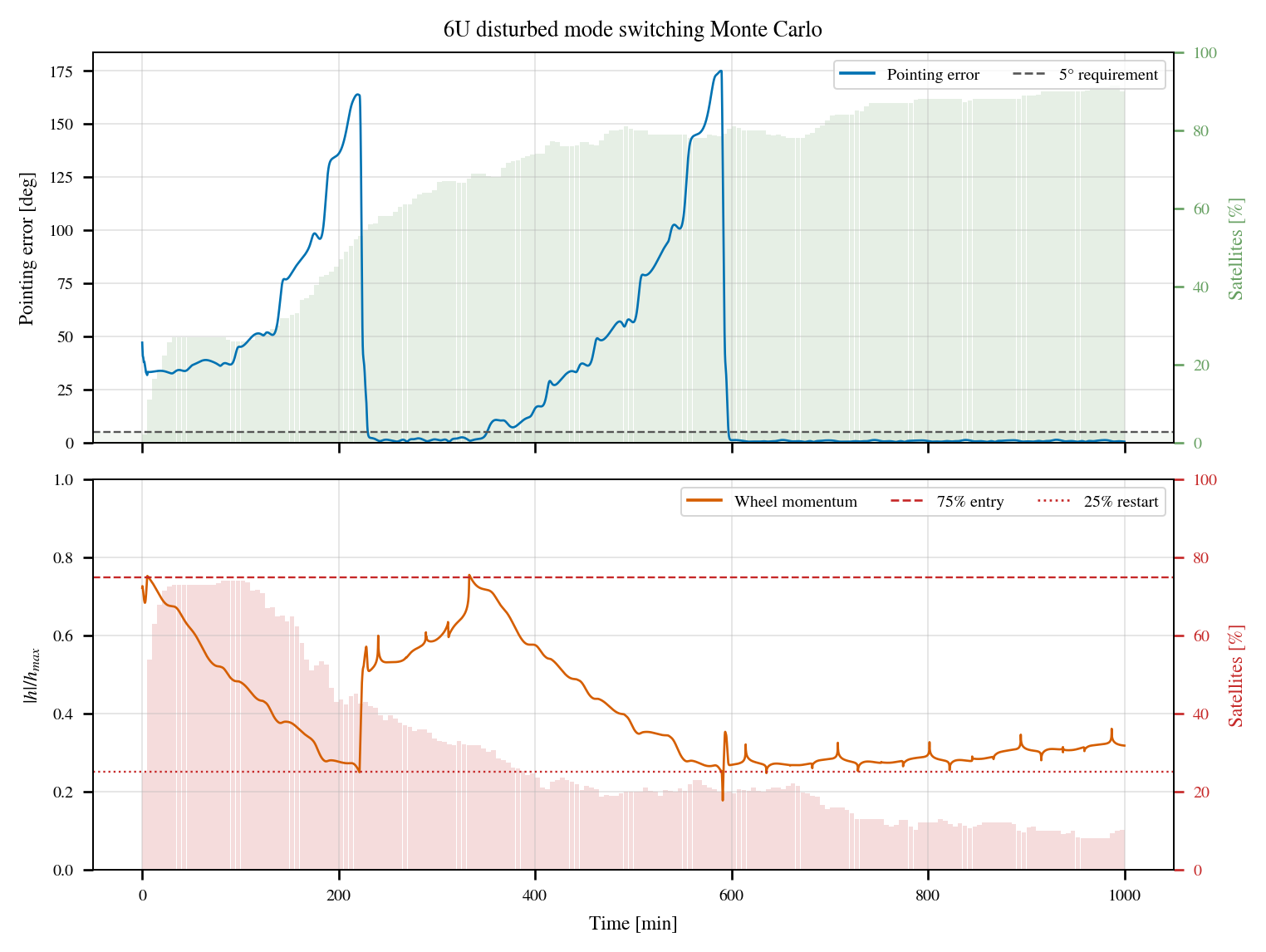}
    \caption{Mode-switching momentum-management performance for the 6U
spacecraft over 100 Monte Carlo simulations. The bars show, as a function
of time, the fraction of Monte Carlo runs operating in pointing and
desaturation modes. The line shows a single representative Monte Carlo
run to illustrate the mode-switching behavior.}
    \label{fig:desat_example}
\end{figure*}

Figure~\ref{fig:desat_example} shows the mode-switching strategy for the
6U spacecraft with the actuator limits from Table~\ref{tab:6u_estimator_setup}, including a representative pointing and desaturation time
history together with the resulting Monte Carlo mode statistics. This
study uses true-state feedback with $k_p=2.9\times10^{-4}$,
$k_d=8.7\times10^{-3}$, and $k_h=1.0\times10^{-3}$. The
fraction of time spent in desaturation provides a direct measure of the
operational cost of momentum management, since this time is unavailable
for useful pointing. The pointing uptime is initially low because the
preceding slew drives the reaction wheel toward saturation, requiring
frequent desaturation early in the run. As the simulation progresses, this
transient effect diminishes and the uptime approaches approximately 90\%,
with subsequent saturation driven primarily by the accumulation of
disturbance-induced momentum.

\subsection{Co-Allocation}
Mode switching preserves pointing performance while in the pointing mode, but
requires dedicated desaturation intervals during which useful pointing is
lost. An alternative is to unload the reaction wheel continuously while
maintaining attitude control, accepting some degradation in pointing accuracy.

We implement this by blending the actuator commands generated by the nominal
pointing controller and the desaturation controller,

\begin{equation}
    \boxed{
    \mathbf u
    =
    (1-\gamma)\mathbf u_{\mathrm{point}}
    +
    \gamma\mathbf u_{\mathrm{desat}},
    \qquad 0\leq\gamma\leq1 .
    }
    \label{eq:coallocation}
\end{equation}

The pointing command $\mathbf u_{\mathrm{point}}$ is obtained from the same
LP allocation used in Equation~\ref{eq:slew_lp}, while
$\mathbf u_{\mathrm{desat}}$ is generated using the momentum-dumping and
rate-damping law of Section~\ref{sec:mode_switching}.

\begin{figure}[t]
    \centering
    \includegraphics[width=\columnwidth]{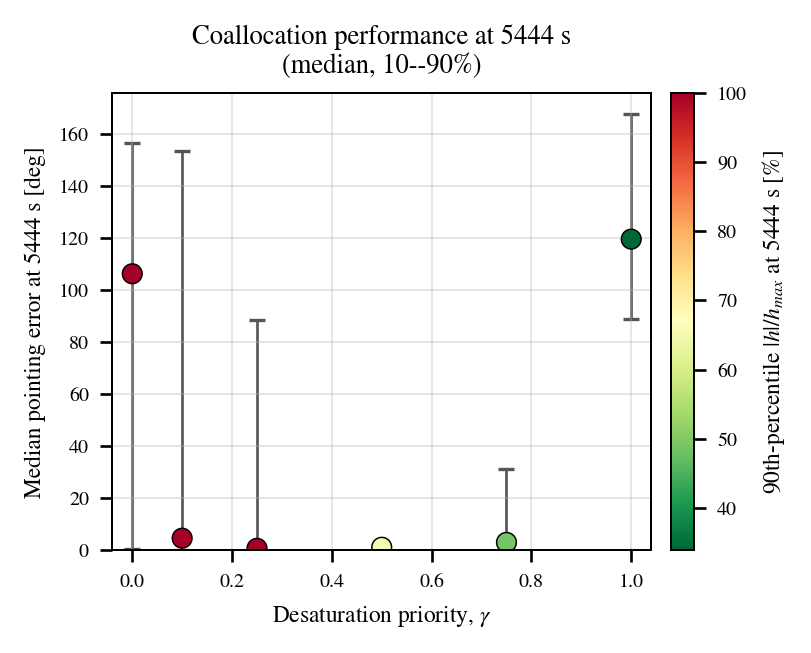}
    \caption{Co-allocation performance for the 6U spacecraft as a function of
    desaturation priority $\gamma$. Markers show the median pointing error,
    with error bars spanning the 10th--90th percentiles, while marker color
    indicates the 90th-percentile reaction-wheel momentum as a percentage of
    maximum capacity.}
    \label{fig:coallocation}
\end{figure}

Figure~\ref{fig:coallocation} shows the effect of varying $\gamma$ for the
6U spacecraft. At low values of $\gamma$, insufficient unloading causes the
wheel to saturate rapidly, degrading pointing performance. At high values,
excessive authority is devoted to desaturation, again increasing pointing
error. Between these extremes, a broad intermediate region maintains wheel
momentum while retaining high pointing accuracy. Co-allocation therefore
replaces the discrete pointing downtime of mode switching with a tunable
continuous trade between pointing and momentum management.

\section{Finite-Horizon Planning}\label{sec:planning}
The momentum-management strategies of
Section~\ref{sec:momentum_management} are reactive: they respond to the
instantaneous attitude error and wheel state without considering how the
magnetic control geometry will evolve. A finite-horizon planner can instead
use this future information when selecting the attitude and actuator
trajectory.

We use a feasibility-aware trajectory planner~\cite{planner} based on the Augmented
Lagrangian Trajectory Optimizer (ALTRO)~\cite{altro}. The planner
propagates a model of the spacecraft, orbit, and geomagnetic field over a
finite horizon and optimizes the complete actuator trajectory subject to the
spacecraft dynamics and actuator constraints. Pointing error, reaction-wheel
momentum, and control effort are included simultaneously in the objective.
The resulting trajectory can therefore sacrifice locally optimal pointing or
actuation when doing so improves future magnetic authority or reduces wheel
momentum. This foresight comes at the cost of substantially greater onboard
computation than the reactive methods considered above.

\begin{figure}[t]
    \centering
    \includegraphics[width=\columnwidth]{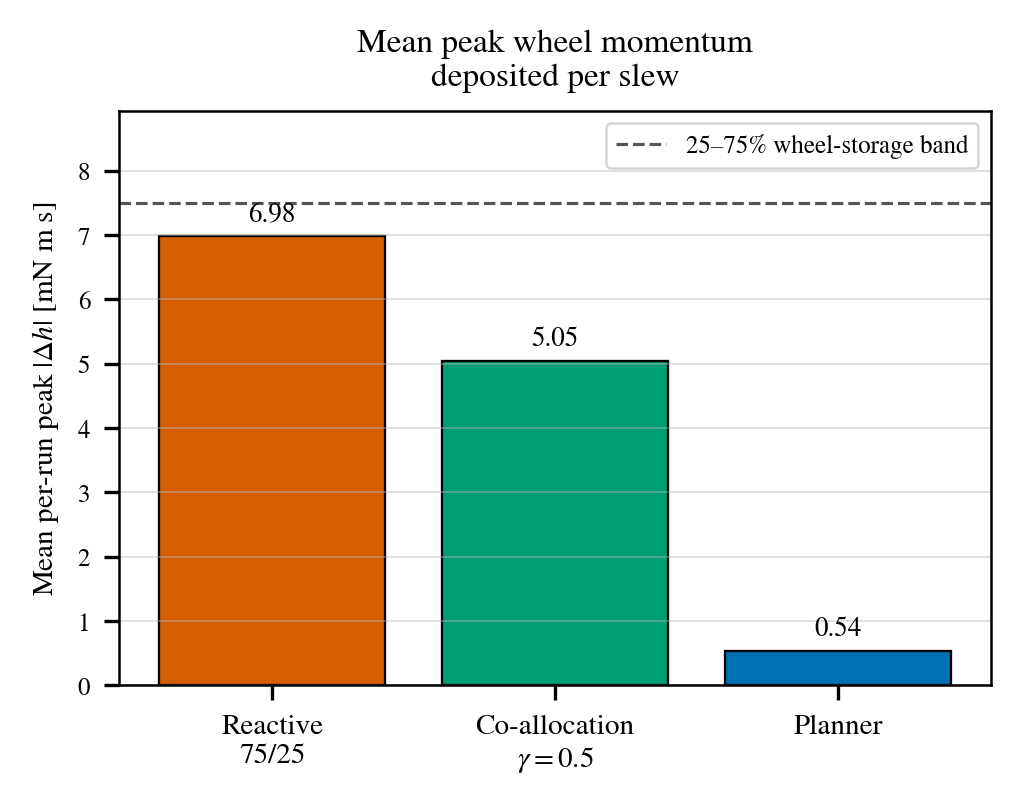}
    \caption{Mean peak change in reaction-wheel momentum per 6U
    slew for reactive mode switching, continuous co-allocation with
    $\gamma=0.5$, and feasibility-aware finite-horizon planning. The planner
    substantially reduces momentum accumulation by accounting for future
    actuator and magnetic-field geometry when constructing the slew.}
    \label{fig:planner_momentum_slew}
\end{figure}

Figure~\ref{fig:planner_momentum_slew} compares the mean peak change in wheel momentum
per slew. Mode switching and co-allocation leave
approximately $6.98$ and $5.05~\mathrm{mN\,m\,s}$ of mean peak momentum change,
respectively, whereas the feasibility-aware planner reduces this to
$0.54~\mathrm{mN\,m\,s}$. Rather than correcting momentum accumulation after
it occurs, the planner selects a slew trajectory that avoids depositing most
of the momentum in the first place.

\begin{figure}[t]
    \centering
    \includegraphics[width=\columnwidth]{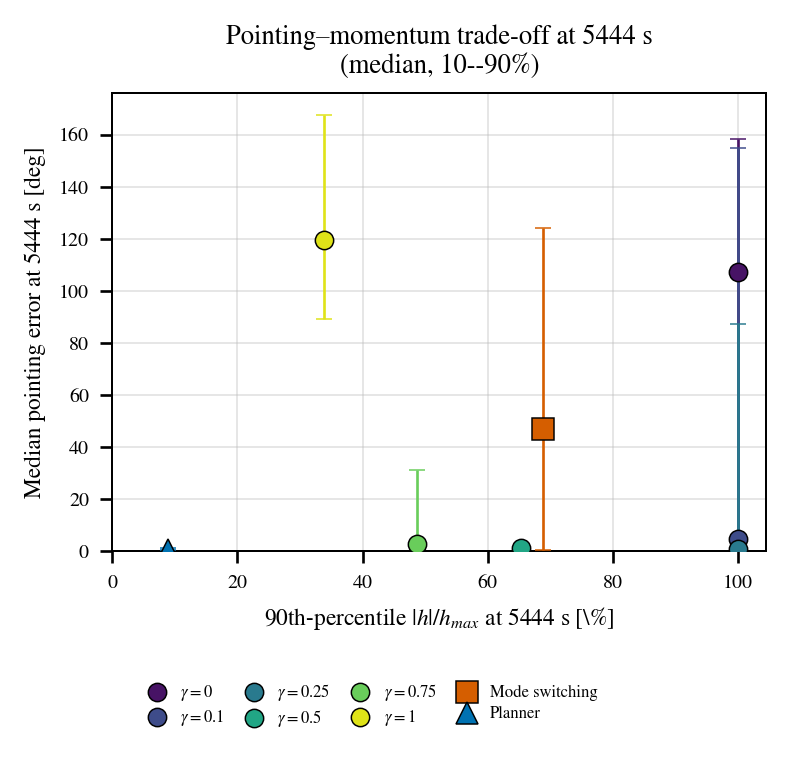}
    \caption{Pointing--momentum trade-off for the 6U spacecraft. Co-allocation
    results are shown across desaturation priorities $\gamma$, together with
    mode switching and the feasibility-aware planner. The planner achieves both
    low pointing error and low reaction-wheel momentum by optimizing the
    maneuver over a finite horizon.}
    \label{fig:planner_tradeoff}
\end{figure}

The resulting pointing--momentum trade is shown in
Figure~\ref{fig:planner_tradeoff}. Reactive mode switching and the
co-allocation sweep expose the expected compromise between pointing
accuracy and remaining wheel momentum. The planner moves the solution toward
the lower-left region of this trade space, simultaneously achieving low
pointing error and low stored momentum.

\section{Mission Capability and Uptime}\label{sec:mission}
\subsection{BeaverCube II Case Study}
\label{sec:bc2_case}

\begin{table}[t]
\centering
\caption{BeaverCube II controller-in-the-loop evaluates a 3-MTQ, 1-reaction-wheel spacecraft
during a simulated ground-station pass.}
\label{tab:bc2_setup}
\footnotesize
\setlength{\tabcolsep}{3pt}

\begin{tabularx}{\columnwidth}{@{}p{0.32\columnwidth}X@{}}
\toprule
\multicolumn{2}{@{}l}{\emph{Spacecraft}}\\
\midrule
Bus & BeaverCube II, {4}~kg \\
Inertia &
\setlength{\arraycolsep}{3pt}$\begin{bmatrix}
0.03136 & 0.00006 & -0.00671\\
0.00006 & 0.03409 & -0.00012\\
-0.00671 & -0.00012 & 0.01004
\end{bmatrix}$~kg\,m$^2$ \\
Actuators & Three orthogonal MTQs and one $+\hat z$ reaction wheel \\
Limits & {0.2}~A\,m$^2$ MTQ dipole; {2.3}~mN\,m wheel torque;
{3.6}~mN\,m\,s capacity \\
Boresight & $+\hat y$ \\
\midrule

\multicolumn{2}{@{}l}{\emph{Environment and simulation}}\\
\midrule
Orbit & Circular, {635}~km altitude \\
Disturbances & Gravity-gradient, drag, and solar-radiation pressure \\
Ground pass & Boston, $42.36^\circ$\,N, $71.06^\circ$\,W \\
Time step & $\Delta t={2}$~s \\
Duration & {1000}~s simulation spanning the horizon-to-horizon pass \\
Monte Carlo & {100} randomized runs \\
\midrule

\multicolumn{2}{@{}l}{\emph{Control}}\\
\midrule
Controller & LP MTQ--reaction-wheel co-allocation \\
Gains & $k_p={5.0\times10^{-5}}$,
$k_d={2.0\times10^{-3}}$\\
Pointing & Ground-station line-of-sight tracking with $5^\circ$ link criterion \\
\bottomrule
\end{tabularx}
\end{table}

To evaluate the 3+1 architecture in a representative mission scenario, we
consider BeaverCube II, a 3U CubeSat requiring ground-station
tracking~\cite{beavercube2}. Relevant spacecraft and mission parameters are
given in Table~\ref{tab:bc2_setup}. Unlike inertial pointing, this task
requires continuous tracking of a moving ground target throughout the pass.

\begin{figure}[t]
   \centering
   \includegraphics[width=\columnwidth]
   {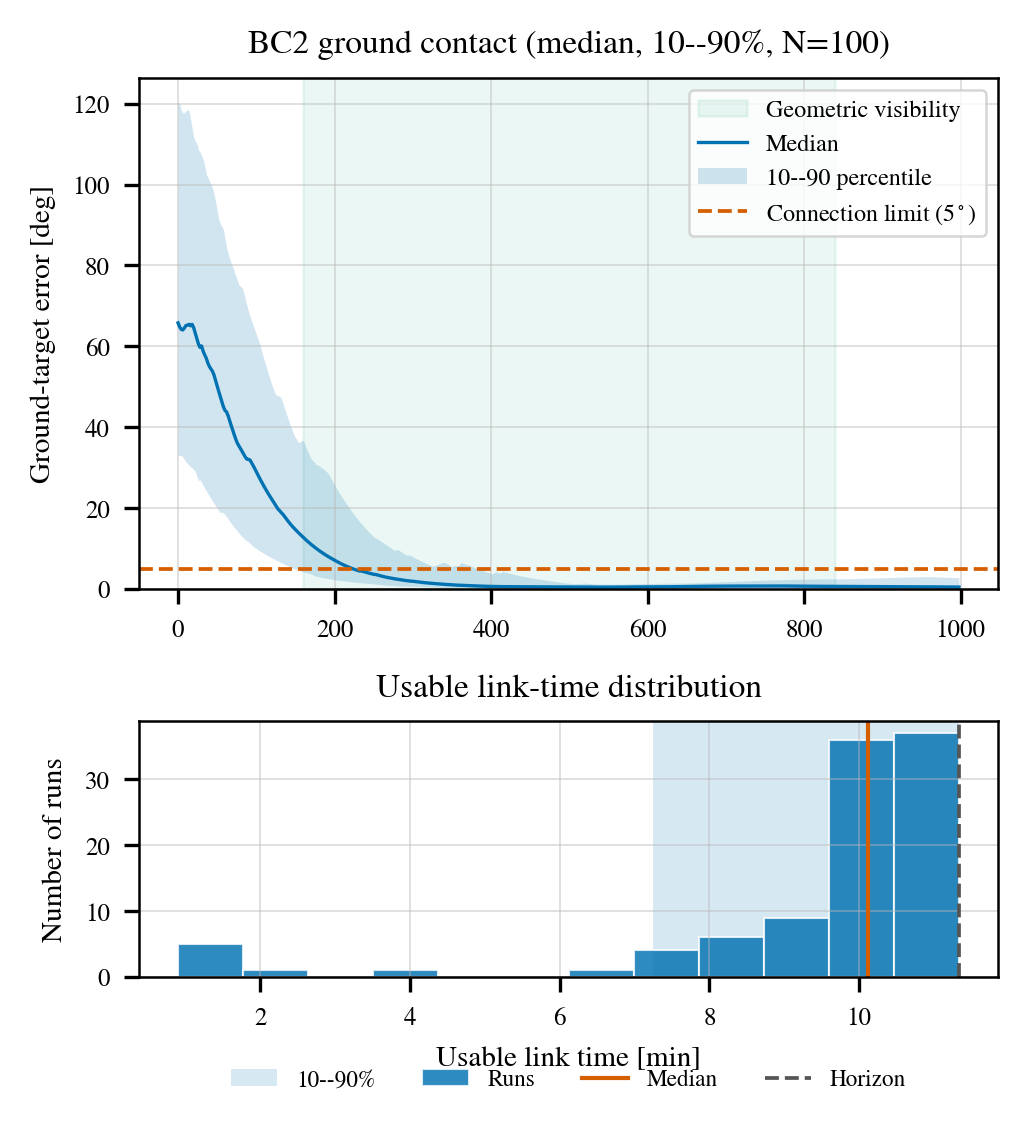}
   \caption{BeaverCube II ground-station tracking with 3+1 and LP allocation.
   Top: median pointing error with the 10--90 percentile band relative to the
   $5^\circ$ connection limit. Bottom: histogram of usable contact time across
   100 Monte Carlo runs; the median is $10.12~\mathrm{min}$ and the 10--90
   percentile range is $7.25$--$11.33~\mathrm{min}$.}
   \label{fig:bc2_ground_tracking}
\end{figure}

Using 3+1 with LP allocation, the spacecraft successfully acquires the ground
station from randomized initial attitudes and tracks it through the pass
(Figure~\ref{fig:bc2_ground_tracking}). The median pointing error falls below
the $5^\circ$ connection requirement shortly after acquisition. Across the
100 Monte Carlo runs, the median usable contact time is
$10.12~\mathrm{min}$, with a 10--90 percentile range of
$7.25$--$11.33~\mathrm{min}$, compared with a geometric maximum of
$11.33~\mathrm{min}$, demonstrating effective mission-level tracking with the
3+1 architecture.

\subsection{Uptime Performance}
\label{sec:uptime}

The preceding sections establish that 3+1 can achieve useful pointing with
LP allocation, but sustained mission performance depends on how reaction-wheel
momentum is managed. We therefore combine the 6U pointing results with the
momentum accumulation and desaturation behavior of the mode-switching,
co-allocation, and finite-horizon planning strategies.

\begin{figure}[t]
    \centering
    \includegraphics[width=\columnwidth]{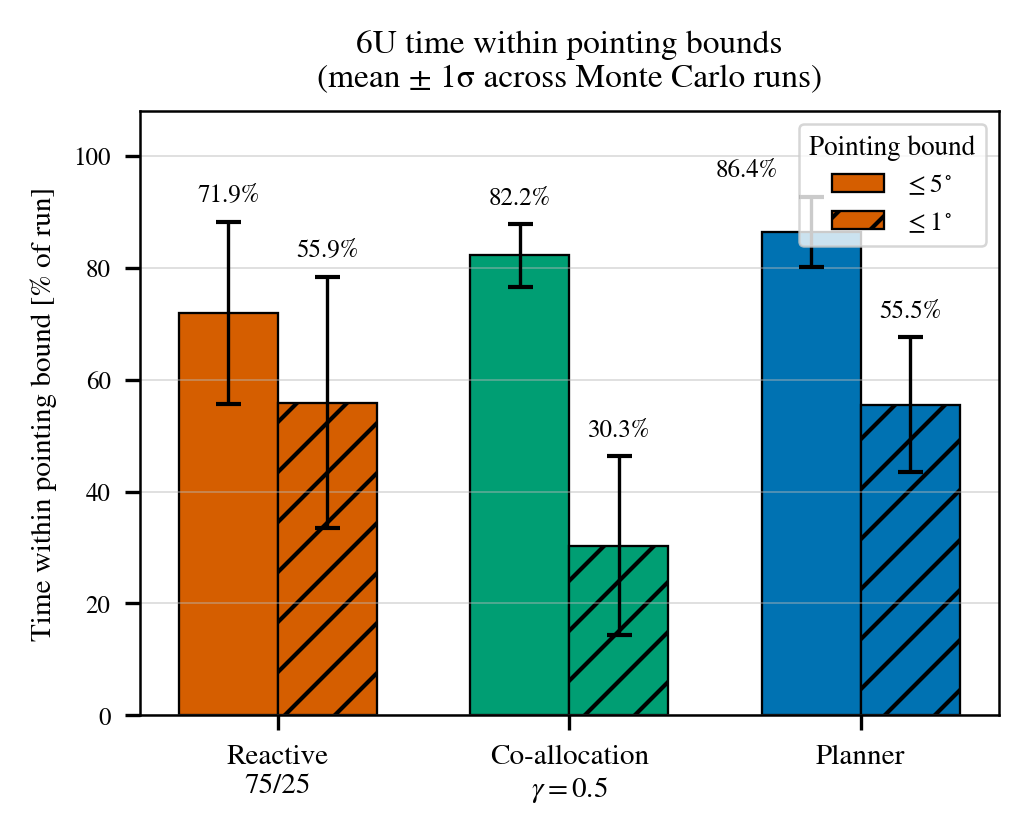}
    \caption{Fraction of 6U simulation time spent within $5^\circ$ and
    $1^\circ$ of the commanded pointing direction for reactive mode
    switching, co-allocation with $\gamma=0.5$, and the feasibility-aware
    planner. Co-allocation improves coarse-pointing availability by reducing
    explicit desaturation downtime, while mode switching retains better
    fine-pointing accuracy.}
    \label{fig:uptime_pointing_fraction}
\end{figure}

Figure~\ref{fig:uptime_pointing_fraction} shows the fraction of time spent
within $5^\circ$ and $1^\circ$ of the commanded pointing direction. At the
$5^\circ$ level, co-allocation outperforms reactive mode switching. By continuously unloading the
wheel, it reduces the frequency of large momentum excursions and therefore
avoids some of the explicit pointing downtime associated with mode switching.
The trade reverses for fine pointing: mode switching spends more time within
$1^\circ$, since pointing and desaturation are separated rather than
simultaneously competing for actuator authority. The planner provides the
highest $5^\circ$ availability and comparable fine-pointing performance,
although its $1^\circ$ result is slightly below the reactive case.

\begin{figure}[t]
    \centering
    \includegraphics[width=\columnwidth]{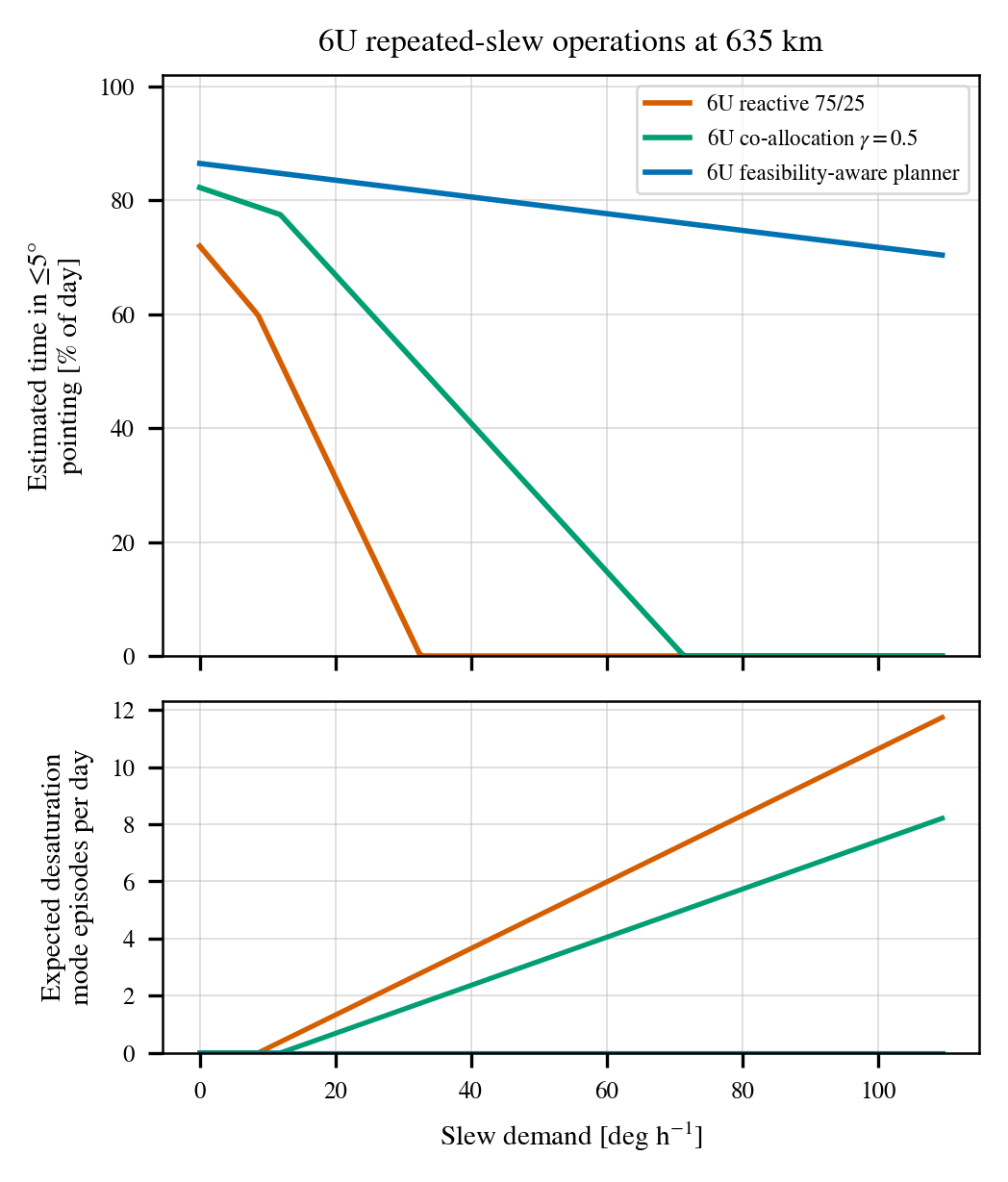}
    \caption{Estimated 6U operational uptime as a function of repeated-slew
    demand. Top: fraction of the day spent within $5^\circ$ pointing.
    Bottom: expected number of desaturation-mode episodes per day. Reactive
    mode switching and co-allocation lose availability as slew demand
    increases, whereas finite-horizon planning remains effective over a much
    broader operating range by limiting wheel-momentum accumulation during
    each slew.}
    \label{fig:uptime_slew_demand}
\end{figure}

The distinction becomes more pronounced as slew demand increases.
Figure~\ref{fig:uptime_slew_demand} estimates daily pointing availability
using the measured momentum deposited per slew together with the corresponding
desaturation burden. Reactive mode switching degrades first as repeated slews
drive increasingly frequent desaturation episodes. Co-allocation extends the
useful operating range by reducing momentum accumulation, but eventually also
loses pointing availability as slew demand rises. The planner remains
substantially less sensitive because it shapes each maneuver to limit momentum
buildup before desaturation is required.

These results highlight that the principal benefit of improved momentum
management is not necessarily lower instantaneous pointing error, but greater
mission availability. Mode switching favors fine-pointing quality at the cost
of explicit downtime, co-allocation trades some accuracy for fewer
desaturation interruptions, and finite-horizon planning achieves the highest
overall uptime by reducing the momentum burden at its source.

\section{Discussion}\label{sec:discussion}

The results consistently show that the transition from 3+0 to 3+1 is
qualitatively more important than the actuator count alone suggests. The
geometric analysis of Section~\ref{sec:geometric_analysis} shows that adding a
single reaction wheel expands the instantaneous torque set from a plane to a
three-dimensional volume for almost all magnetic geometries
(Figure~\ref{fig:torque_envelopes}). The closed-loop results of
Section~\ref{sec:slewing_performance} confirm the practical consequence:
3+1 pointing performance lies much closer to 3+3 than to 3+0 across both vector
and quaternion objectives (Figure~\ref{fig:slew_final}).

This improvement does not remove the geometry dependence of magnetic actuation.
The disturbance-rejection sizing map of
Figure~\ref{fig:disturbance_rejection} shows that useful 3+1 performance depends
on the balance between reaction-wheel torque and magnetorquer authority, with
diminishing benefit from oversizing either actuator independently. Together
with the SWaP-C comparison of Table~\ref{tab:swap}, this defines the main
hardware trade: 3+1 can recover much of the control capability of 3+3 while
retaining a substantially reduced wheel complement.

The principal limitation is reaction-wheel momentum management. As predicted by
Section~\ref{sec:momentum_management_geometry}, arbitrary pointing and
torque-free unloading are generally incompatible. The mode-switching,
co-allocation, and finite-horizon approaches of
Sections~\ref{sec:momentum_management} and~\ref{sec:planning} therefore trade
pointing accuracy, downtime, momentum regulation, and computational complexity.
The resulting mission-level availability trends in
Figs.~\ref{fig:uptime_pointing_fraction} and
\ref{fig:uptime_slew_demand} indicate that momentum management, rather than
nominal pointing authority, is the main operational constraint on 3+1.

These results suggest that 3+1 is most attractive for SWaP-C-constrained
missions that require substantially greater pointing capability than 3+0, but
can tolerate geometry-dependent authority and active momentum management.
Missions requiring uninterrupted high-precision three-axis control or frequent
aggressive slewing remain better suited to conventional multiwheel
architectures.

\section{Conclusion}\label{sec:conclusion}

This paper evaluates the 3+1 actuator architecture as an intermediate option
between magnetorquer-only and conventional multiwheel attitude control. The
addition of a single reaction wheel fundamentally changes the available control
geometry, providing three-dimensional instantaneous torque authority for almost
all magnetic-field orientations. Under the conditions studied, this moves 3+1
pointing performance substantially closer to 3+3 than to 3+0.

The remaining limitation is not nominal pointing capability, but the finite
momentum capacity of the single wheel. Disturbance rejection therefore depends
on balanced actuator sizing, while sustained operation requires explicit
momentum-management strategies. Reactive mode switching, continuous
co-allocation, and finite-horizon planning provide progressively different
trade-offs between pointing accuracy, availability, momentum regulation, and
computational cost.

Overall, 3+1 should not be viewed as a replacement for 3+3, but as a distinct
intermediate architecture. For missions whose pointing and availability
requirements are compatible with active momentum management, one reaction wheel
can recover a disproportionate fraction of the capability of a full wheel set
while preserving much of the hardware simplicity of magnetic actuation.

\end{document}